\documentclass[aps,prd,reprint,superscriptaddress,nofootinbib,longbibliography,floatfix]{revtex4-2}

\usepackage[T1]{fontenc}
\usepackage[utf8]{inputenc}
\usepackage{amsmath,amssymb}
\usepackage{graphicx}
\usepackage{booktabs}
\usepackage{xcolor}
\usepackage[colorlinks=true,allcolors=blue]{hyperref}

\graphicspath{{figures/}}

\newif\ifshownotes
\shownotestrue

\newcommand{\lmax}{\ell_{\max}}
\newcommand{\khat}{\hat\kappa}
\newcommand{\ghat}{\hat\gamma}

\begin{document}

\title{Deterministic spectral solution of the pNRQCD Lindblad equation for bottomonium with quantified truncation errors}

\author{Tariq Mahmood}
\email[Corresponding author: ]{tariqmahmood.chep@pu.edu.pk}
\affiliation{Center for High Energy Physics, University of the Punjab, Lahore 54590, Pakistan}

\author{Aftab Ahmad}
\email[]{aftabahmad@gu.edu.pk}
\affiliation{Institute of Physics, Gomal University, 29220 Dera Ismail Khan, Khyber Pakhtunkhwa, Pakistan}

\author{Alfredo Raya}
\email[]{alfredo.raya@umich.mx}
\affiliation{Facultad de Ingenier\'{\i}a El\'ectrica, Universidad Michoacana de San Nicol\'as de Hidalgo, Morelia, Michoac\'an, Mexico}
\affiliation{Centro de Ciencias Exactas, Universidad del B\'{\i}o-B\'{\i}o, Casilla 447, Chill\'an, Chile}

\author{HassabAlla M.~A.~Mahmoud}
\email[]{hmahmoud@kku.edu.sa}
\affiliation{Department of Physics, College of Science, King Khalid University, Abha 61413, Saudi Arabia}

\date{\today}

\begin{abstract}
The evolution of a heavy quark-antiquark pair in the quark-gluon plasma can be described by a Lindblad equation derived from potential nonrelativistic QCD. It is usually solved by averaging over quantum trajectories, so weakly populated states carry a statistical error that shrinks slowly. We solve the same leading-order equation deterministically. The density matrix, summed over magnetic quantum numbers, is expanded in a Laguerre basis, and the coupled color and angular momentum blocks are evolved directly. For bottomonium in a cooling medium, 28 radial functions and seven partial waves fix the overlaps with the $1S$, $2S$, $1P$, $3S$ and $2P$ states to better than $10^{-4}$ in relative terms, at a cost of a few seconds. The results agree at the $0.2$--$0.4\%$ level with published matrix solutions at equal angular cutoff, and they reproduce published trajectory results obtained with hydrodynamic temperature profiles across centrality. Spatially extended observables behave differently: the mean radius does not converge uniformly in this basis, and a second solver on a position lattice is needed to obtain it. Tangent equations supply exact sensitivities to the transport coefficients $\kappa$ and $\gamma$, and they show that the $1S$ and $2S$ overlaps respond to $\gamma$ with opposite signs. Charmonium is used as a stress test of the scale hierarchy, and a comparison with CMS data serves to identify which ingredients are missing for the excited states.
\end{abstract}

\maketitle

\section{Introduction}
\label{sec:intro}

Bound states of a heavy quark and its antiquark are produced early in a heavy-ion collision and then cross the medium formed around them. Since the proposal of Matsui and Satz~\cite{Matsui1986}, their suppression has been read as a signal of deconfinement. At the LHC the pattern is clear for bottomonium: the $\Upsilon(1S)$ is suppressed, the $\Upsilon(2S)$ more strongly so, and the $\Upsilon(3S)$ is barely visible~\cite{CMS2019,CMS2024}. Turning these measurements into statements about the plasma requires a theory of how the pair evolves in real time~\cite{Andronic2024}.

Screening alone does not provide it. The in-medium potential has an imaginary part~\cite{Laine2007,Brambilla2008}, which means that the pair exchanges color and energy with its environment and must be treated as an open quantum system. Potential nonrelativistic QCD (pNRQCD)~\cite{Pineda1998,Brambilla2000,Brambilla2005} gives a systematic route to the corresponding evolution equation. When the inverse size of the bound state is much larger than the temperature, and the temperature is much larger than the binding energy, the reduced density matrix of the pair obeys a Lindblad equation~\cite{Lindblad1976,Gorini1976} in which the medium enters through only two transport coefficients, $\kappa$ and $\gamma$~\cite{Brambilla2017,Brambilla2018}. Lattice studies constrain both~\cite{Brambilla2019,Leino2020,Brambilla2025lat}. Related master equations, derived under other scale assumptions, are reviewed in Refs.~\cite{Akamatsu2022,AkamatsuReview2026}, and a more general form was proposed recently~\cite{Daddi2026}.

The first solutions of the pNRQCD equation evolved the density matrix on a radial lattice and kept only $S$ and $P$ waves~\cite{Brambilla2017,Brambilla2018}. The cost of that approach motivated the use of quantum trajectories~\cite{Dalibard1992}, implemented in the QTraj code~\cite{Brambilla2021,Omar2022}. A trajectory is a wave function that evolves under a non-Hermitian Hamiltonian and undergoes random jumps between color and angular momentum states. Stochastic unraveling has also been applied to related equations~\cite{Miura2022}. In pNRQCD it has carried most of the later progress: hydrodynamic backgrounds and momentum anisotropies~\cite{Brambilla2021b}, corrections in the ratio of binding energy to temperature~\cite{Brambilla2022,Brambilla2022err}, regeneration through quantum jumps~\cite{Brambilla2023}, rapidity dependence~\cite{Strickland2023}, fluctuating initial conditions~\cite{Alalawi2023}, improved potentials~\cite{Brambilla2024}, thermalization~\cite{Brambilla2026}, phase-space structure~\cite{Magorsch2026}, and an extension beyond the dipole limit~\cite{Beraudo2026}.

Trajectories have a price, however. An observable such as the overlap with the $2P$ state is an average dominated by rare events, and its error falls only as the inverse square root of the sample. Reference~\cite{Omar2022} quotes of the order of $10^{5}$ trajectories for a single temperature history. A statistical floor also makes it hard to isolate systematic effects, or to take derivatives with respect to the transport coefficients.

Here we return to the direct solution of the density matrix, with two changes that make it inexpensive. The first is not new: rotational symmetry allows the sum over magnetic quantum numbers to be carried out analytically, which leaves one radial matrix for each color state and partial wave~\cite{Brambilla2021}. The second is a compact radial representation. Laguerre functions scaled to the Bohr radius, familiar as Sturmian functions in atomic physics~\cite{Rotenberg1962}, contain the ground state exactly and need only a few tens of elements to describe the excited states. With both in place the truncation error can be measured, not estimated, and derivatives of any observable follow from linear equations solved alongside the original one.

The paper is organized as follows. Section~\ref{sec:theory} recalls the evolution equation and derives the reduced form. Section~\ref{sec:numerics} presents the numerical method and its convergence, including the case in which it fails. Published results are confronted in Sec.~\ref{sec:validation}, and Sec.~\ref{sec:cost} deals with sampling requirements and with neural solvers. Sensitivities to the transport coefficients are the subject of Sec.~\ref{sec:sensitivity}. Sections~\ref{sec:charm} and~\ref{sec:cms} probe the limits of the approach with charmonium and with LHC data, and Sec.~\ref{sec:conclusions} contains our conclusions.

\section{Evolution equation}
\label{sec:theory}

\subsection{Lindblad equation from pNRQCD}

We consider a pair with quark mass $m$ in a medium at temperature $T$, under the hierarchy $1/a_0\gg \pi T, m_D\gg |E|$, where $a_0$ is the Bohr radius, $m_D$ the Debye mass and $E$ the binding energy. The density matrix is block diagonal in color, $\rho=\mathrm{diag}(\rho_s,\rho_o)$, and evolves according to~\cite{Brambilla2017,Brambilla2018}
\begin{equation}
\frac{d\rho}{dt}=-i[H,\rho]+\sum_{n,i}\left(C_i^n\rho\, C_i^{n\dagger}-\tfrac12\{C_i^{n\dagger}C_i^n,\rho\}\right).
\label{eq:lindblad}
\end{equation}
With $N_c=3$ and $C_F=4/3$, the Hamiltonian is
\begin{equation}
H=\begin{pmatrix}h_s&0\\0&h_o\end{pmatrix}+\frac{\gamma r^2}{2}\begin{pmatrix}1&0\\0&\frac{7}{16}\end{pmatrix},
\label{eq:hamiltonian}
\end{equation}
where $h_s=\mathbf p^2/m-C_F\alpha_s/r$ and $h_o=\mathbf p^2/m+\alpha_s/(6r)$ are the vacuum Hamiltonians of the singlet and the octet. The collapse operators read
\begin{equation}
C_i^0=\sqrt{\frac{\kappa}{8}}\,r_i\begin{pmatrix}0&1\\\sqrt8&0\end{pmatrix},\qquad
C_i^1=\sqrt{\frac{5\kappa}{16}}\,r_i\begin{pmatrix}0&0\\0&1\end{pmatrix}.
\label{eq:collapse}
\end{equation}
The coefficient $\kappa$ controls dissociation and momentum diffusion, while $\gamma$ shifts the energy levels. Both have dimension of energy cubed, so we write $\kappa=\khat T^3$ and $\gamma=\ghat T^3$. For the Coulombic ground state, $a_0=2/(mC_F\alpha_s)$ and first-order perturbation theory yields the width and mass shift~\cite{Brambilla2018}
\begin{equation}
\Gamma_{1S}=3a_0^2\kappa,\qquad \delta M_{1S}=\tfrac32a_0^2\gamma .
\label{eq:width}
\end{equation}

\subsection{Coupled radial blocks}

\begin{figure}[t]
\includegraphics[width=\columnwidth]{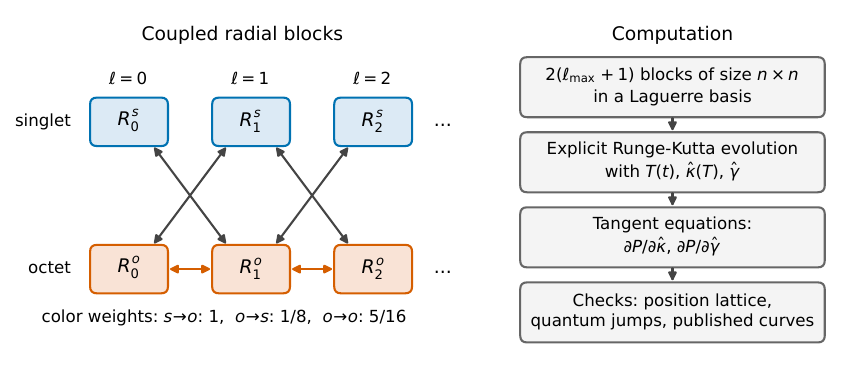}
\caption{Structure of the calculation. Left: radial blocks $R^c_\ell$ and the dipole transitions that connect them; every transition changes $\ell$ by one unit, and a singlet can only become an octet. Right: sequence of computational steps.}
\label{fig:scheme}
\end{figure}

An isotropic medium and an isotropic initial state preserve rotational symmetry. It is then enough to follow the sum over magnetic quantum numbers introduced in Ref.~\cite{Brambilla2021},
\begin{equation}
R^c_\ell=\sum_{m}\rho_c^{\ell m;\ell m},\qquad c=s,o,
\end{equation}
which is an operator in the radial coordinate alone. Its trace is the probability of finding the pair in color state $c$ with angular momentum $\ell$. The dipole operators connect neighboring partial waves. After the angular integrals are done, a transition $\ell\to\ell+1$ carries weight $(\ell+1)/(2\ell+1)$ and a transition $\ell\to\ell-1$ carries weight $\ell/(2\ell+1)$. We absorb the square roots of these weights into the radial matrices
\begin{equation}
D_{\ell+1,\ell}=\sqrt{\tfrac{\ell+1}{2\ell+1}}\,\langle \ell+1|r|\ell\rangle,\quad
D_{\ell-1,\ell}=\sqrt{\tfrac{\ell}{2\ell+1}}\,\langle \ell-1|r|\ell\rangle,
\end{equation}
and Eq.~\eqref{eq:lindblad} becomes
\begin{align}
\frac{dR^c_\ell}{dt}={}&-i[H^c_\ell,R^c_\ell]
-\frac{\kappa g_c}{2}\{\Lambda_\ell,R^c_\ell\}\nonumber\\
&+\kappa\sum_{c'}w_{c'\to c}\sum_{\ell'=\ell\pm1}D_{\ell\ell'}R^{c'}_{\ell'}D^{T}_{\ell\ell'},
\label{eq:reduced}
\end{align}
with $\Lambda_\ell=\sum_{\ell'=\ell\pm1}D^{T}_{\ell'\ell}D_{\ell'\ell}$. The color weights follow from Eq.~\eqref{eq:collapse}: $w_{s\to o}=1$, $w_{o\to s}=1/8$ and $w_{o\to o}=5/16$, with $g_s=1$ and $g_o=7/16$. Figure~\ref{fig:scheme} shows the resulting network of blocks.

A cutoff $\lmax$ is imposed by removing the channel $\lmax\to\lmax+1$ from the gain and loss terms at the same time. Equation~\eqref{eq:reduced} then keeps the Lindblad form for any truncation, so that trace and positivity are properties of the generator and do not have to be enforced by hand. The prescription coincides with the one used in Ref.~\cite{Brambilla2021} for trajectories with finite $\lmax$, which makes a comparison at equal cutoff meaningful.

\section{Numerical method}
\label{sec:numerics}

\subsection{Laguerre basis and time evolution}

In each partial wave we expand on the orthonormal functions
\begin{equation}
\phi_{k\ell}(r)=\left(\tfrac{2}{b}\right)^{3/2}\!\sqrt{\tfrac{k!}{(k+2\ell+2)!}}\;x^\ell e^{-x/2}L_k^{2\ell+2}(x),\quad x=\tfrac{2r}{b},
\label{eq:basis}
\end{equation}
with $k=0,\dots,n-1$. The choice $b=a_0$ places the ground state exactly in the first function. The functions $r_i\phi_{1S}$, which are the ones reached by a single jump, are also contained in the basis. Equation~\eqref{eq:width} is therefore reproduced to rounding accuracy for any $n\geq 1$ and $\lmax\geq1$. Matrix elements of $\mathbf p^2$, $1/r$, $r$ and $r^2$ are polynomials times an exponential, and Gauss--Laguerre quadrature integrates them exactly.

The state consists of $2(\lmax+1)$ Hermitian matrices of size $n\times n$. For $n=28$ and $\lmax=6$ this amounts to about $1.1\times10^{4}$ complex numbers, against $7.5\times10^{6}$ for the density matrix before the sum over $m$. We integrate Eq.~\eqref{eq:reduced} with an explicit eighth-order Runge--Kutta scheme and adaptive steps~\cite{Virtanen2020}. One precaution matters. Rounding errors generate a small anti-Hermitian component that can grow if commutators are evaluated under the assumption of exact Hermiticity, and we remove it at every evaluation of the right-hand side. With this in place the trace is conserved to a few parts in $10^{14}$ and we find no negative eigenvalues beyond rounding.

\subsection{Convergence of bound-state overlaps}

Our reference problem is the one defined in Ref.~\cite{Brambilla2021}: $m=4.881$~GeV, $a_0=0.742$~GeV$^{-1}$, $\khat=2.6$, $\ghat=0$, and a pair prepared in the $1S$ state at $t=0.6$~fm in a medium that cools as $T=425\,\mathrm{MeV}\,(0.6\,\mathrm{fm}/t)^{1/3}$~\cite{Bjorken1983} until $t=2.95$~fm. We follow the overlaps
\begin{equation}
P_{\nu\ell}(t)=\langle\nu\ell|R^s_\ell(t)|\nu\ell\rangle
\end{equation}
with the vacuum Coulomb states, and compare them with a calculation at $n=40$ and $\lmax=8$.

\begin{figure*}[t]
\includegraphics[width=0.92\textwidth]{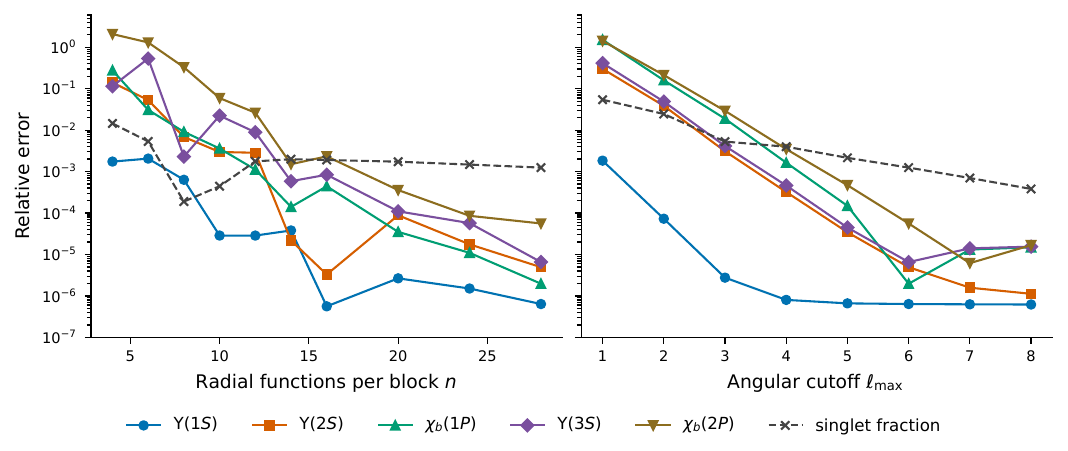}
\caption{Relative error of the final overlaps, and of the total singlet probability, with respect to the calculation with $n=40$ and $\lmax=8$. Left: dependence on the number of radial functions at $\lmax=6$. Right: dependence on the angular cutoff at $n=28$. The initial state is $\Upsilon(1S)$.}
\label{fig:convergence}
\end{figure*}

Figure~\ref{fig:convergence} displays the outcome. Each additional partial wave improves the excited overlaps by roughly one order of magnitude, a consequence of the fact that a contribution from angular momentum $\ell$ needs at least $\ell$ jumps up and $\ell$ down to return to a low partial wave. A cutoff $\lmax=1$ is good to $0.2\%$ for the $1S$ state but overestimates the $1P$ overlap by a factor of $2.5$. At $n=28$ and $\lmax=6$ the largest error among the five states is $6\times10^{-5}$, and it belongs to the $2P$. The converged values are $P_{1S}=0.25732$, $P_{2S}=3.5010\times10^{-3}$, $P_{1P}=1.9099\times10^{-3}$, $P_{3S}=7.324\times10^{-4}$ and $P_{2P}=3.998\times10^{-4}$. A run with $n=20$ and $\lmax=6$, accurate to $4\times10^{-4}$ for all of them, takes $1.5$~s on a two-core machine.

\subsection{Extended observables}
\label{sec:radius}

Not every observable behaves so well. The total singlet probability converges only at the $10^{-3}$ level in the same range, as the dashed lines of Fig.~\ref{fig:convergence} indicate. The mean radius of the pair is worse. With $\lmax=1$ the final value of $\langle r\rangle/(1.5\,a_0)$ is $3.90$ for $b=a_0$ and $n=24$, and $4.34$ for $b=2a_0$ and $n=32$; with $\lmax=6$ the same two choices give $4.74$ and $7.88$. The $1S$ overlap, in contrast, changes by less than $10^{-5}$ between them.

The reason lies in the octet component, which feels a repulsive potential and spreads over distances where a finite set of exponentially decaying functions has poor resolution. To settle the matter we wrote a second solver, described in Appendix~\ref{app:lattice}, that works on a position lattice and shares no matrix elements with the first. It yields $4.10$ for $\lmax=1$ and $4.33$ for $\lmax=8$, and for $\lmax=1$ the result moves by only $0.01$ when the box is doubled. For the $1S$ overlap at $\lmax=1$ the lattice gives $0.2478$, $0.2550$ and $0.2571$ at spacings $0.2\,a_0$, $0.1\,a_0$ and $0.05\,a_0$. Extrapolating the last two quadratically in the spacing gives $0.2578$, in agreement with the spectral value $0.25780$. The two methods complement each other. We use the spectral basis for bound-state overlaps, where it is far more accurate, and the lattice for radii.

\section{Comparison with published results}
\label{sec:validation}

\subsection{Bjorken cooling}

\begin{figure*}[t]
\includegraphics[width=0.95\textwidth]{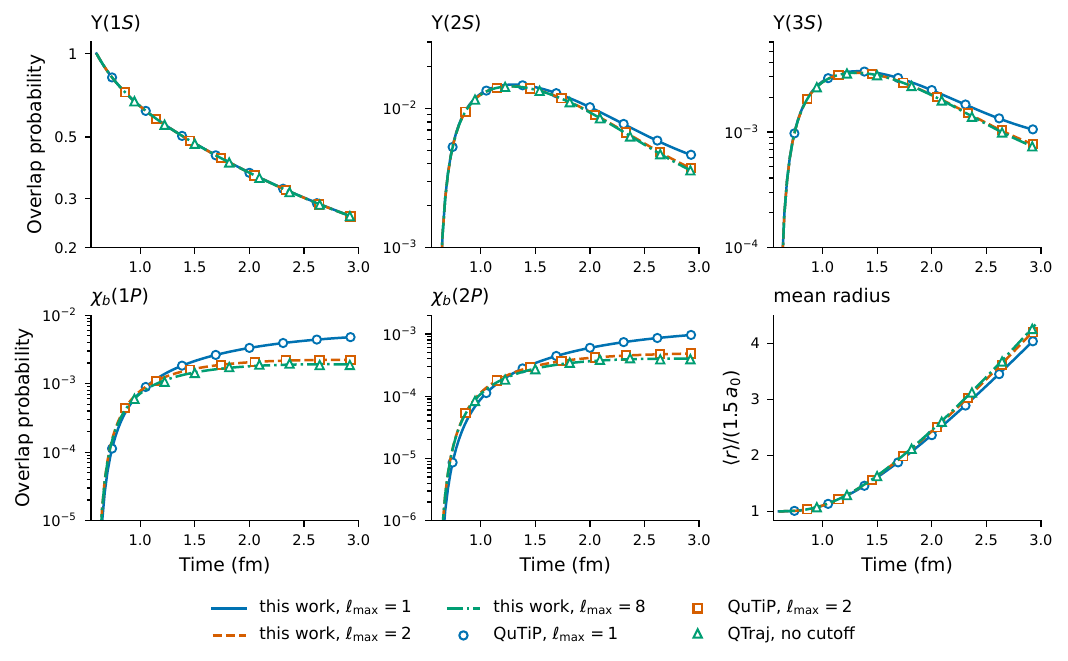}
\caption{Evolution of an initial $\Upsilon(1S)$ state with Bjorken cooling. Lines: this work, with the spectral solver for the overlaps and the lattice solver for the mean radius. Symbols: curves of Ref.~\cite{Brambilla2021}, sampled at a few times for clarity.}
\label{fig:curves}
\end{figure*}

Reference~\cite{Brambilla2021} presents this benchmark for two codes, a matrix solution obtained with QuTiP~\cite{Johansson2013} at $\lmax=1$ and $2$, and trajectories at $\lmax=1$, $2$ and without cutoff. The curves are embedded as vector graphics in the source files of the article, so their coordinates can be read without the uncertainty of manual digitization (Appendix~\ref{app:extraction}). Figure~\ref{fig:curves} and Table~\ref{tab:deviation} summarize the comparison for the five overlaps and the mean radius.

\begin{table}[b]
\caption{Root-mean-square relative deviation, in percent, between this work and the curves of Ref.~\cite{Brambilla2021} for $1<t<2.95$~fm. The last column compares our results at $\lmax=8$ with trajectories without angular cutoff.}
\label{tab:deviation}
\begin{ruledtabular}
\begin{tabular}{lccc}
Observable & QuTiP & QuTiP & QTraj\\
 & $\lmax=1$ & $\lmax=2$ & no cutoff\\
\hline
$\Upsilon(1S)$ & 0.20 & 0.19 & 0.24\\
$\Upsilon(2S)$ & 0.26 & 0.27 & 0.53\\
$\Upsilon(3S)$ & 0.32 & 0.34 & 0.60\\
$\chi_b(1P)$ & 0.19 & 0.20 & 3.83\\
$\chi_b(2P)$ & 0.22 & 0.21 & 3.76\\
$\langle r\rangle$ & 0.16 & 0.42 & 0.44\\
\end{tabular}
\end{ruledtabular}
\end{table}

Agreement with the matrix solutions is at the $0.2$--$0.4\%$ level for every observable. Our own lattice solver deviates from the spectral value of the $1S$ overlap by $1\%$ at a spacing of $0.1\,a_0$ and by $0.3\%$ at half that spacing. Reference~\cite{Brambilla2021} used $0.1\,a_0$ with a different discretization, so an effect of the lattice is a natural explanation for the residual, although we cannot separate it from the resolution of the extracted curves. The trajectory results without cutoff show larger deviations for the $P$ waves, close to $4\%$. Those states are reached only through jumps, and Sec.~\ref{sec:cost} shows that they carry the largest sampling error.

\subsection{Hydrodynamic profiles and centrality}

A harder test uses the path-averaged temperatures of the same reference, generated with anisotropic hydrodynamics for Pb-Pb collisions at $\sqrt{s_{NN}}=5.02$~TeV, together with the temperature-dependent $\khat(T)$ fitted to lattice data~\cite{Leino2020} and $\ghat=-1.75$. The medium acts from $0.6$~fm until the temperature falls below $250$~MeV. We take both functions from the published figures and evolve pure $1S$ and $2S$ initial states for each centrality class.

\begin{figure*}[t]
\includegraphics[width=0.92\textwidth]{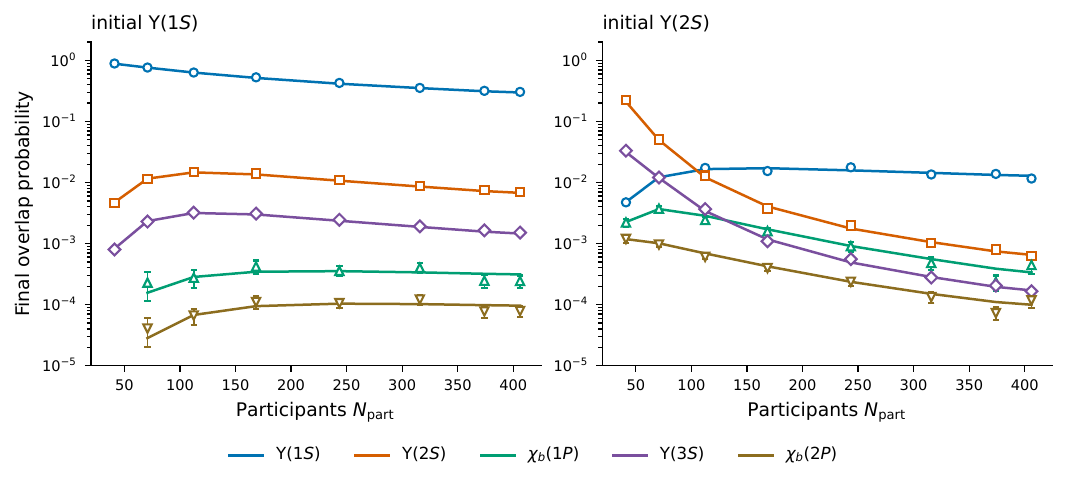}
\caption{Final overlaps as a function of the number of participants for initial $\Upsilon(1S)$ (left) and $\Upsilon(2S)$ (right) states, with hydrodynamic temperature profiles, lattice-based $\khat(T)$ and $\ghat=-1.75$. Lines: this work. Symbols: trajectory averages of Ref.~\cite{Brambilla2021}, with their statistical bands drawn as error bars.}
\label{fig:centrality}
\end{figure*}

Figure~\ref{fig:centrality} covers ten combinations of initial and final states over more than four orders of magnitude. For an initial $\Upsilon(1S)$ the survival probability agrees with a root-mean-square deviation of $1.7\%$, and the $2S$ and $3S$ overlaps with one of $3\%$. There is a small systematic trend, since our values lie slightly below the published ones in central collisions. The $P$ waves differ by about $20\%$, in line with their published statistical bands. For an initial $\Upsilon(2S)$ the root-mean-square difference is between one and two half widths of the published statistical band for all five final states. That half width reaches $10\%$ for the survival probability in central events. Peripheral classes above $60\%$ are left out because the medium then acts for only $0.05$~fm, and the result depends on how precisely the end of the evolution is read from the figure.

This configuration also exposes a slower convergence. A negative $\gamma$ adds an inverted oscillator to the Hamiltonian, which pushes the pair outward and populates the edge of the basis. In central collisions with an initial $2S$ state, the $2P$ overlap drops from $2.0\times10^{-4}$ with $n=24$ to $1.1\times10^{-4}$ with $n=40$ and $\lmax=8$. The curves in Fig.~\ref{fig:centrality} use the larger basis for centralities below $30\%$.

\section{Sampling cost and neural solvers}
\label{sec:cost}

\subsection{Trajectories needed for a given precision}

To measure how demanding each overlap is, we implemented quantum jumps in the same truncated basis, so that the average over trajectories must converge to the deterministic value. Table~\ref{tab:sampling} compares both for $16\,384$ trajectories. All estimates fall within $1.3$ standard errors of the direct solution. From the variance of a single trajectory one obtains the sample needed for a relative error of $1\%$.

\begin{table}[t]
\caption{Overlaps at $t=2.95$~fm for the benchmark of Sec.~\ref{sec:numerics} with $n=24$ and $\lmax=6$. The estimates use $16\,384$ trajectories with their standard error, and $N_{1\%}$ is the number of trajectories for a relative statistical error of one percent.}
\label{tab:sampling}
\begin{ruledtabular}
\begin{tabular}{lccc}
State & Direct & Trajectories & $N_{1\%}$\\
\hline
$\Upsilon(1S)$ & $0.25732$ & $0.2615\pm0.0034$ & $2.8\times10^{4}$\\
$\Upsilon(2S)$ & $3.501\times10^{-3}$ & $(3.41\pm0.11)\times10^{-3}$ & $1.7\times10^{5}$\\
$\Upsilon(3S)$ & $7.32\times10^{-4}$ & $(7.09\pm0.29)\times10^{-4}$ & $2.6\times10^{5}$\\
$\chi_b(2P)$ & $4.00\times10^{-4}$ & $(3.91\pm0.35)\times10^{-4}$ & $1.3\times10^{6}$\\
$\chi_b(1P)$ & $1.910\times10^{-3}$ & $(1.83\pm0.19)\times10^{-3}$ & $1.6\times10^{6}$\\
\end{tabular}
\end{ruledtabular}
\end{table}

The $P$ waves would require more than a million trajectories, whereas the direct solution takes seconds. This comparison should be read with care. Trajectories store a wave function in place of a matrix, need no angular cutoff, and allow the statistical average to be combined with the average over production points and paths through the fireball. They remain the natural choice for event-by-event hydrodynamics~\cite{Alalawi2023,Liu2026}. A direct solution is most useful where a few temperature histories must be known precisely, as in benchmarks, parameter scans and derivatives.

\subsection{Residual-trained networks}

Physics-informed networks~\cite{Raissi2019} have been applied to heavy-quark diffusion in an expanding medium~\cite{Fan2026}, neural density operators have been used to solve a Lindblad equation in the Schwinger model~\cite{Lin2024}, and quantum circuits have been proposed for open systems in heavy-ion physics~\cite{deJong2021}. It is reasonable to ask whether such tools help here. We examined two shallow architectures on the smallest version of the problem, in which only $\phi_{1S}$ and its three dipole partners are retained and Eq.~\eqref{eq:lindblad} reduces to four populations,
\begin{equation}
\dot{\mathbf p}=\kappa a_0^2\begin{pmatrix}-3&0&0&\frac18\\0&-1&\frac38&0\\0&1&-\frac{21}{16}&\frac{5}{16}\\3&0&\frac{15}{16}&-\frac{7}{16}\end{pmatrix}\mathbf p ,
\label{eq:four}
\end{equation}
ordered as singlet $S$, singlet $P$, octet $S$ and octet $P$. One architecture uses hyperbolic tangents with fixed random weights. The other uses expectation values of two-qubit circuits, $\cos a$, $\cos a\cos b$ and $\sin a\sin b$, with angles linear in time. In both cases the output layer is linear and is trained by least squares on the residual of Eq.~\eqref{eq:four}, with normalization built in.

\begin{table}[b]
\caption{Root-mean-square error of the populations of Eq.~\eqref{eq:four} over $5$~fm for the most demanding case, $m=1.5$~GeV, $\alpha_s=0.35$, $T=400$~MeV, $\khat=2$. Medians over 20 draws of the hidden weights. Times are for a single solution on 401 points.}
\label{tab:networks}
\begin{ruledtabular}
\begin{tabular}{lccc}
Method & One interval & Ten intervals & Time (ms)\\
\hline
Hyperbolic tangent & $8.3\times10^{-4}$ & $1.4\times10^{-8}$ & 16--18\\
Two-qubit circuit & $1.7\times10^{-2}$ & $3.4\times10^{-7}$ & 17--18\\
Matrix exponential & \multicolumn{2}{c}{$4\times10^{-15}$} & 0.4\\
\end{tabular}
\end{ruledtabular}
\end{table}

Table~\ref{tab:networks} gives the outcome. A single fit over the whole interval struggles with the fast initial transient, and splitting the interval repairs the problem. Even so, the matrix exponential~\cite{Moler2003} is more accurate by several orders of magnitude and about 40 times faster. The result is expected on general grounds. The problem is linear, so residual training amounts to solving it by collocation in a nonstandard basis. The circuit features are elementary trigonometric functions evaluated classically, and no quantum advantage is implied. The same argument applies to larger systems after projection onto a Krylov space: once the projected generator is known, its exponential is available and a network can only add an error of its own. Neural representations may still be useful where linear algebra has no shortcut, for instance as surrogates across many temperature histories or for nonlinear extensions, but that is a different claim from solving Eq.~\eqref{eq:lindblad} itself.

\section{Sensitivity to transport coefficients}
\label{sec:sensitivity}

Because Eq.~\eqref{eq:reduced} is linear in $R$ and depends linearly on $\khat$ and $\ghat$, the derivatives $\partial R/\partial\khat$ and $\partial R/\partial\ghat$ obey the same equation with an additional source. We integrate the three systems together. Central finite differences confirm the resulting sensitivities to within $2\times10^{-7}$.

\begin{figure*}[t]
\includegraphics[width=0.98\textwidth]{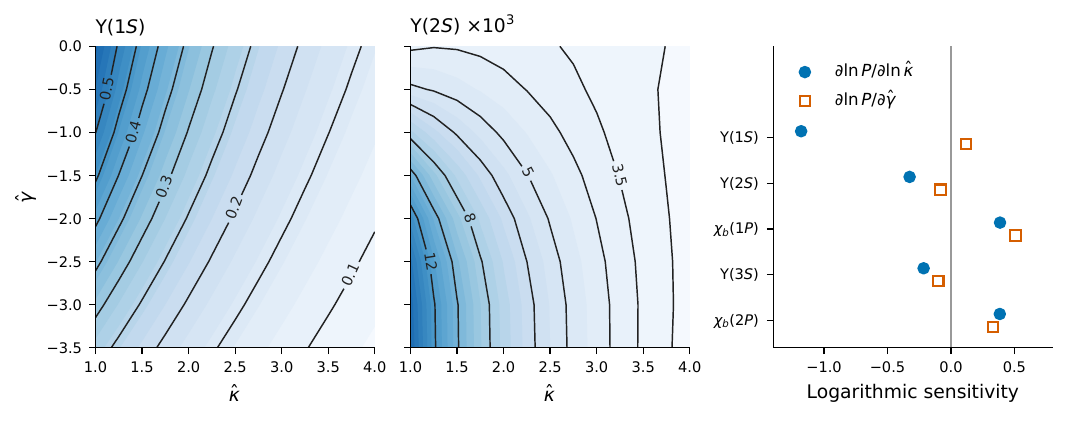}
\caption{Dependence on the transport coefficients for an initial $\Upsilon(1S)$ state with Bjorken cooling. Left and center: final overlaps with $\Upsilon(1S)$ and $\Upsilon(2S)$, the latter multiplied by $10^3$. Right: logarithmic sensitivities at $\khat=2.6$ and $\ghat=0$.}
\label{fig:transport}
\end{figure*}

\begin{table}[b]
\caption{Logarithmic sensitivities of the final overlaps for an initial $\Upsilon(1S)$. Benchmark: $\khat=2.6$, $\ghat=0$, Bjorken cooling. Central collisions: $0$--$5\%$ hydrodynamic profile, with $\khat(T)$ from Ref.~\cite{Leino2020} rescaled by a common factor and $\ghat=-1.75$.}
\label{tab:sensitivity}
\begin{ruledtabular}
\begin{tabular}{lcccc}
 & \multicolumn{2}{c}{Benchmark} & \multicolumn{2}{c}{Central collisions}\\
State & $\partial\ln P/\partial\ln\khat$ & $\partial\ln P/\partial\ghat$ & $\partial\ln P/\partial\ln\khat$ & $\partial\ln P/\partial\ghat$\\
\hline
$\Upsilon(1S)$ & $-1.18$ & $\phantom{-}0.12$ & $-0.78$ & $\phantom{-}0.25$\\
$\Upsilon(2S)$ & $-0.33$ & $-0.08$ & $-1.00$ & $-0.32$\\
$\Upsilon(3S)$ & $-0.22$ & $-0.10$ & $-1.01$ & $-0.42$\\
$\chi_b(1P)$ & $\phantom{-}0.39$ & $\phantom{-}0.51$ & $\phantom{-}1.46$ & $\phantom{-}0.99$\\
$\chi_b(2P)$ & $\phantom{-}0.38$ & $\phantom{-}0.33$ & $\phantom{-}1.24$ & $\phantom{-}0.62$\\
\end{tabular}
\end{ruledtabular}
\end{table}

Figure~\ref{fig:transport} and Table~\ref{tab:sensitivity} contain the main physical message of this section. A larger $\khat$ suppresses all the $S$-wave overlaps and enhances the $P$ waves, which are fed by jumps. A more negative $\ghat$ lowers the $1S$ survival but raises the overlap with the $2S$ and $3S$. The contours of the first two panels of Fig.~\ref{fig:transport} cross at a finite angle, so in this model the $1S$ and $2S$ yields constrain $\khat$ and $\ghat$ in different combinations. A measurement of the $1S$ alone leaves a direction in the plane undetermined.

These numbers also put the truncation error in perspective. The central lattice fit at $300$~MeV is $\khat=1.44$, with an uncertainty band from $0.91$ to $1.98$, and the range adopted for $\ghat$ in Ref.~\cite{Brambilla2021} is $-1.75\pm1.75$. In the linear approximation, each of them translates into a variation of roughly $30$--$45\%$ in the $1S$ survival for central collisions. Numerical errors of $10^{-4}$ are irrelevant at that level. What a deterministic solver contributes is the ability to compute the derivatives cleanly and to attribute any discrepancy to physics and not to statistics.

\section{Charmonium as a stress test}
\label{sec:charm}

\begin{figure*}[t]
\includegraphics[width=0.95\textwidth]{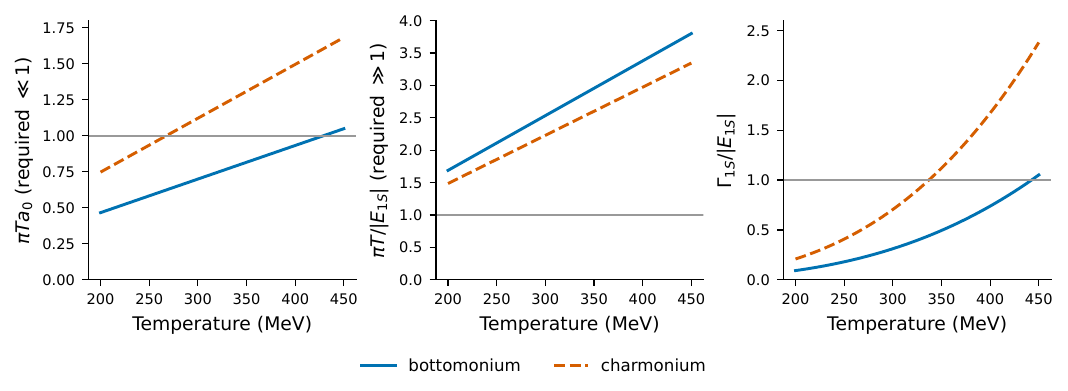}
\caption{Scale ratios that control the validity of the evolution equation. Left: thermal scale against inverse Bohr radius. Center: thermal scale against binding energy of the $1S$ state. Right: width of Eq.~\eqref{eq:width} for $\khat=2.6$ against the same binding energy.}
\label{fig:scales}
\end{figure*}

Nothing in Eq.~\eqref{eq:reduced} prevents its use for charmonium, and the numerical solution is just as stable. The question is whether the outcome has a meaning. Figure~\ref{fig:scales} plots the relevant ratios for bottomonium, with the parameters used above, and for charmonium, with $m=1.67$~GeV and $a_0=1.19$~GeV$^{-1}$~\cite{Brambilla2019}.

For bottomonium the condition $\pi Ta_0\ll1$ is satisfied only marginally: the product grows from $0.58$ at $250$~MeV to $0.99$ at $425$~MeV. For charmonium it already exceeds unity at $300$~MeV and reaches $1.59$ at the higher temperature. The dipole expansion then has no small parameter. The Coulombic picture is under strain as well, since the Bohr radius quoted above corresponds to $\alpha_s=0.75$, to be compared with $0.41$ for bottomonium. In addition, the width at $425$~MeV is twice the binding energy, so the ground state is no longer a well-defined quasiparticle.

Numerical behavior follows the same order. At a constant temperature of $300$~MeV, with $\khat=2$, $\ghat=-1$ and $3$~fm of evolution, raising $\lmax$ from $3$ to $4$ at $n=16$ changes the bottomonium survival by a few parts in $10^{6}$ and the charmonium survival by $0.2\%$. The charmonium value itself, $0.036$, is well determined as a solution of the equation. We do not interpret it as a prediction for $J/\psi$ suppression, because numerical convergence cannot restore a hierarchy that the system does not have. Even for bottomonium the ratio $\pi T/|E|$ lies between $2.1$ and $3.6$, and corrections in the binding energy over the temperature are known to matter~\cite{Brambilla2022,Brambilla2023}.

\section{What is missing in a comparison with data}
\label{sec:cms}

Survival probabilities are not nuclear modification factors. We make the comparison all the same, as a diagnostic of which ingredients the present setup lacks. For each centrality class we evolve the $1S$, $2S$, $1P$, $3S$ and $2P$ states separately, with the hydrodynamic profiles of Sec.~\ref{sec:validation}, and combine the results with the feed-down matrix $F$ and the cross sections given in Ref.~\cite{Brambilla2021}. Two versions are considered. In the first, only the survival of each state is retained,
\begin{equation}
R_{AA}^i=\frac{(F\,S\,\vec\sigma_{\rm dir})_i}{(F\vec\sigma_{\rm dir})_i},\qquad S=\mathrm{diag}(P_{i\to i}).
\label{eq:raa}
\end{equation}
In the second, $S$ is replaced by the full matrix of probabilities $P_{j\to i}$, so that a $1S$ produced initially can leave the medium as a $2S$. Inside each $P$-wave multiplet the final yield is shared in proportion to the direct cross sections.

\begin{figure*}[t]
\includegraphics[width=0.92\textwidth]{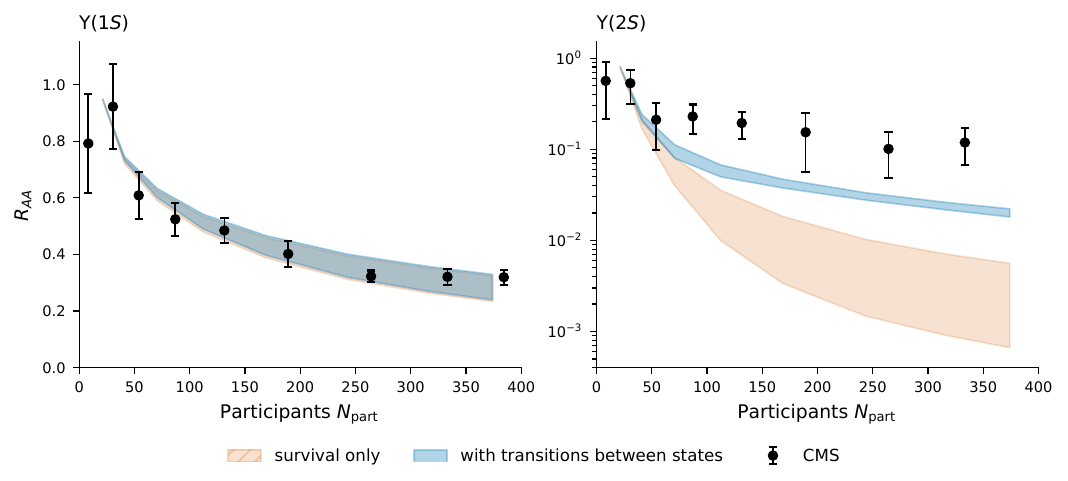}
\caption{Diagnostic comparison with the CMS data of Ref.~\cite{CMS2019}. Bands cover $-1.75\leq\ghat\leq0$ with the central lattice fit for $\khat(T)$. Error bars combine statistical and systematic uncertainties in quadrature. The most central $\Upsilon(2S)$ bin, reported by CMS as an upper limit, is not shown. No parameter has been adjusted.}
\label{fig:raa}
\end{figure*}

The $\Upsilon(1S)$ is compatible with the data for most centralities (Fig.~\ref{fig:raa}), and the transitions between states change it by only a few percent. The $\Upsilon(2S)$ tells another story. With survival alone, $R_{AA}$ in the $0$--$5\%$ class lies between $7\times10^{-4}$ and $6\times10^{-3}$, far below the measured values close to $0.1$ in central collisions. Including transitions raises it to about $0.02$, an increase by a factor of $27$ for $\ghat=-1.75$ and of $4$ for $\ghat=0$. In central collisions, most of the $2S$ mesons that emerge in this calculation were therefore not $2S$ mesons at the start.

A factor of five or more is still missing, and the likely origin is the initial state. We start from an incoherent mixture of eigenstates, whereas the pair is produced as a compact wave packet that is a coherent superposition of them. The calculations of Ref.~\cite{Brambilla2021} with such a packet give a $2S$ survival larger by more than an order of magnitude than those starting from the eigenstate. Three further ingredients would have to be added: an average over paths in place of an averaged temperature, the evolution below $250$~MeV, and corrections beyond leading order in the binding energy over the temperature~\cite{Brambilla2022,Brambilla2023}.


\section{Conclusions}
\label{sec:conclusions}

We have shown that the leading-order pNRQCD Lindblad equation for bottomonium can be solved directly, without sampling, on an ordinary computer. A Laguerre basis adapted to the Bohr radius makes the difference, because the states of interest are compact even when the pair as a whole is not.

That same property marks the boundary of the method. Bound-state overlaps converge quickly in both truncations, but the mean radius does not, and enlarging the basis at a fixed scale can give a misleading impression of stability. An independent lattice solver exposed the problem. We consider this a useful warning for spectral treatments of open systems with a repulsive channel.

On the physics side, two results deserve further study. The opposite response of the $1S$ and $2S$ overlaps to $\ghat$ offers a handle on a coefficient that is poorly known, and the dominance of transitions in the $2S$ yield means that excited states carry information about jumps more than about survival. Whether both features persist with a coherent initial state and with next-to-leading-order operators is the obvious next question. The operators introduced in Ref.~\cite{Brambilla2022} preserve the block structure of Eq.~\eqref{eq:reduced}, so the extension appears feasible.

\begin{acknowledgments}
AR acknowledges support from SECIHTI (Mexico) and CIC-UMSNH (Mexico) under grants CBF-2026-465 and 18371, respectively. AA thanks to the Institute of Physics, Gomal University for suppoert.
\end{acknowledgments}

\section*{Data availability}
The code and the numerical data behind every figure and table are included in the folders \texttt{code} and \texttt{data} that accompany this manuscript. 

\appendix

\section{Position-lattice solver}
\label{app:lattice}

The second solver represents $r R^c_\ell(r,r')r'$ on a uniform lattice. Each time step is split symmetrically. The unitary part is advanced with the exact exponential of the radial Hamiltonian, whose kinetic term is built in a sine basis on the lattice. The dissipative part is local in the pair $(r,r')$: for every pair it couples the $2(\lmax+1)$ color and angular components through a small matrix,
\begin{equation}
rr'\,G-\tfrac12(r^2+r'^2)\,\mathrm{diag}(\Lambda),
\end{equation}
where $G$ collects the products of color and angular weights and $\Lambda$ their sums. A diagonal similarity transformation makes this matrix symmetric, and it is diagonalized once. Evolution with a time-dependent $\kappa$ then costs two matrix products per block and one local rotation. We used up to $512$ points, boxes of $25.6\,a_0$ and $51.2\,a_0$, and steps of $0.01$~fm. Halving the step changes the $1S$ overlap by $2\times10^{-6}$.

\section{Extraction of published curves}
\label{app:extraction}

The comparisons of Sec.~\ref{sec:validation} rely on the arXiv source of Ref.~\cite{Brambilla2021}. Its figures are vector files, and the coordinates of each curve were converted to physical units with the positions of the axis ticks. As a check, the initial temperatures read from the hydrodynamic curves match the values tabulated in the same article to within $1$~MeV for all centralities. The points of Fig.~\ref{fig:raa} were obtained in the same way from Fig.~5 of Ref.~\cite{CMS2019}.

\bibliography{references}

\end{document}